# High ENSO Self-Predictability in CM4-Trained SamudrACE Does Not Translate into Better Forecast Skill

Jia-Rui Shi[1], Laure Zanna[1], and Alistair Adcroft[2]

*[1]Courant Institute School of Mathematics, Computing, and Data Science, New York University, New York, NY, USA*

*[2]Department of Chemical and Biomolecular Engineering, NYU Tandon School of Engineering, New York University, New York, NY, USA*

* Corresponding author: Jia-Rui Shi (jrshi.climate@gmail.com)

**Key Points:**

- The CM4-trained SamudrACE reproduces the seasonal cycle of ENSO skill and the greater predictability of active ENSO states.
- SamudrACE analog forecasts do not outperform CM4-based forecasts on shared targets and are worse at some longer leads.
- Higher perfect-model skill in SamudrACE is associated with weaker high-frequency variability and more regular ENSO evolution.

# Abstract

Coupled climate emulators permit long integrations and large ensembles at low computational cost, but their apparent predictability depends on the variability they reproduce. We assess El Niño–Southern Oscillation (ENSO) predictability in the CM4-trained SamudrACE, an atmosphere–ocean emulator trained on preindustrial GFDL CM4 output. Model-analog forecasts are evaluated against CERA-20C, across models, and within each model's dynamics. Against CERA-20C, SamudrACE- and CM4-based forecasts have similar anomaly correlations through about seven months, lower for SamudrACE at 8–12 months and beyond about 28 months. With CM4 as the target, SamudrACE analog forecasts fall below climatology beyond about nine months. Perfect-model SamudrACE forecasts have higher skill and a weaker spring predictability barrier than perfect-model CM4. This contrast is associated with weaker high-frequency Niño-3.4 variability, a narrower ENSO spectral peak, and more regular ENSO evolution. High perfect-model skill in a coupled emulator can thus accompany altered variability without improving forecasts of a shared target.

**Plain Language Summary:** Machine-learning climate emulators can simulate the climate system far more cheaply than conventional models. Their forecasts, however, can appear more accurate if the simulated climate is smoother or more regular than the system used for comparison. We examine this issue for El Niño–Southern Oscillation using SamudrACE, a coupled emulator trained on a conventional climate model, GFDL-CM4. SamudrACE shows no clear forecast advantage against the observational target and performs below climatology at longer leads when predicting CM4. SamudrACE is much easier to predict when it forecasts its own evolution. This higher skill occurs alongside weaker short-term variability and more regular transitions of ENSO evolution. Our results link the contrast between internal predictability and forecast performance to the variability of this coupled emulator.

# 1 Introduction

The El Niño–Southern Oscillation (ENSO) is the leading mode of interannual climate variability and a major source of seasonal-to-multi-year predictability. ENSO forecasts are produced with initialized coupled models, statistical and hybrid systems, model analogs, and, increasingly, machine-learning methods trained on observations or model output (Chen & Cane, 2008; Chen et al., 2025; Ding et al., 2018; Ham et al., 2019; Jin et al., 2008; Latif et al., 1998; Tang et al., 2018; Zhao et al., 2024). Skill remains sensitive to initialization season, ENSO phase and amplitude, and the background climate state, and is limited by the spring predictability barrier (Levine & McPhaden, 2015; Lou et al., 2023; Tang et al., 2018).

Coupled-model studies further show that ENSO predictability is strongly state dependent. Active El Niño and La Niña conditions are generally more predictable than neutral states, and strong El Niño events can provide forecasts of opportunity for subsequent multi-year evolution (DiNezio et al., 2017; Jin et al., 2008; Lenssen et al., 2024; Wu et al., 2021). Predictability also varies on multidecadal timescales with changes in ENSO amplitude and background state (Lou et al., 2023). These results make ENSO a useful test of whether a climate emulator reproduces not only mean statistics and variability, but also the forecast-relevant structure of coupled dynamics.

Recent machine-learning Earth-system models, including DLESyM and an E3SMv3-trained version of SamudrACE, extend emulation to long coupled simulations (Cresswell-Clay et al., 2025; Wu et al., 2026). Perfect-model predictability and forecast skill against an external target need not coincide; this distinction is established in ENSO prediction and signal-to-noise studies (Newman & Sardeshmukh, 2017; Scaife & Smith, 2018). Here we examine this distinction in a coupled emulator and its relation to ENSO variability.

We analyze the CM4-trained version of SamudrACE, a fully coupled emulator of the atmosphere–ocean–sea-ice components of GFDL CM4 (Adcroft et al., 2019; Held et al., 2019; Duncan et al., 2026). It couples the three-dimensional ACE2 atmosphere (Watt-Meyer et al., 2025) and Samudra ocean (Dheeshjith et al., 2025) emulators. Here we evaluate ENSO predictability with model-analog forecasts in observational, cross-model, and perfect-model settings, supplemented by lagged-atmosphere ensembles. We ask whether high perfect-model skill in this coupled emulator is accompanied by better forecasts of a shared target, and examine variability that may explain the contrast.

## 2 Data and Methods

### 2.1 Coupled emulator, reference model, and target data

We analyze the CM4-trained SamudrACE, a coupled atmosphere–ocean emulator trained on 150 years of preindustrial GFDL CM4 output. SamudrACE couples ACE2 (Watt-Meyer et al., 2025) to Samudra (Dheeshjith et al., 2025) and produces stable, centuries-long integrations on the common 1° grid used for emulator training (Duncan et al., 2026). The corresponding CM4 preindustrial control simulation provides the physics-based reference. Unless otherwise noted, all predictability calculations use anomalies derived from monthly-mean fields.

Observational hindcasts use CERA-20C for 1901–2009 as the common target (Laloyaux et al., 2016). Its coupled sea surface temperature (SST) and sea surface height (SSH) fields permit the same two-variable analog search used in the model experiments. SST and SSH anomalies use 30-year running calendar-month climatologies calculated separately for the target and analog library. Niño-3.4 indices are linearly detrended, and three-month running means are used for event classification. Cross-model fields are interpolated to a common 1° grid. The early-century ocean state, particularly SSH, is weakly constrained by observations and depends strongly on the reanalysis model and assimilation system. We therefore treat the moving-window results as reanalysis-based estimates, especially before the satellite era, rather than direct observations of multidecadal changes in predictability.

### 2.2 Model-analog forecasts

Our primary forecast framework is the model-analog method (Ding et al., 2018). The target initial condition is defined by monthly SST and SSH anomalies over the tropical Indo-Pacific (30°S–30°N, 30°E–80°W). Candidate analog states are drawn from long monthly sequences of either SamudrACE or CM4 and restricted to the same calendar month as the target initialization.

For each candidate, we compute the combined root-mean-square distance from the target after normalizing the SST and SSH anomaly fields by their respective standard deviations. The closest states are selected, and their subsequent Niño-3.4 anomaly trajectories form the forecast ensemble. We use 20 analog members unless otherwise noted. The SamudrACE target and library use a 500-year rollout, while the CM4 target and library use years 151–650 of the preindustrial control simulation. The SamudrACE analog library is generated from a 500-year free-running emulator simulation, rather than from copied CM4 training trajectories. In perfect-model experiments (see below), candidate states within ±12 months of the target initialization are excluded to remove immediate temporal neighbors. As an offline sensitivity test, we reconstruct perfect-model forecasts using the first 10, 20, and 40 ranked analogs without repeating the analog search or generating new coupled-model integrations.

We use the model-analog framework in three settings:

a) **Observational hindcasts**: CERA-20C provides the target initial conditions and verification targets, while either CM4 or SamudrACE provides the analog library.

b) **Perfect-model experiments**: The target data and analog library come from the same system. We use this setting for perfect-CM4 and perfect-SamudrACE forecasts.

c) **Cross-model experiments:** The target and verification data come from one system and the analog library from the other. In SamudrACE→CM4, for example, CM4 supplies the target initial states and verifying Niño-3.4 evolution, while analog trajectories are selected from SamudrACE.

Forecasts are evaluated with the anomaly correlation coefficient (ACC) for ensemble-mean Niño-3.4 anomalies and the Ranked Probability Skill Score (RPSS) for categorical forecasts. ACC is defined as

$$ACC = \frac{\sum_{i=1}^{N}(f_i-\mu_f)(o_i-\mu_o)}{\sqrt{\left(\sum_{i=1}^{N}(f_i-\mu_f)^2\right)\left(\sum_{i=1}^{N}(o_i-\mu_o)^2\right)}} \qquad \text{(Eq. 1)}$$

where the forecast and target quantities are ensemble-mean and verifying Niño-3.4 anomalies across forecast cases, respectively. RPSS is calculated relative to a climatological categorical forecast (Weigel et al., 2007). Perfect-model thresholds are each system's calendar-month percentiles. Values below the 25th percentile are classified as La Niña, values between the 25th and 75th percentiles as neutral, and values above the 75th percentile as El Niño. El Niño states above the 95th percentile are classified as strong events in the event-stratified analysis. Positive RPSS indicates improvement over climatology. Persistence is included as a simple reference forecast. Uncertainty in the analog forecast metrics is estimated using a circular moving-block bootstrap over initialization years. We resample three-year blocks and use 1,000 bootstrap replicates. The same resamples are applied to forecasts verified against the common observational target, whereas perfect-CM4 and perfect-SamudrACE are resampled independently because they use separate model trajectories.

Target-stratified RPSS evaluates forecasts separately for cases in which El Niño, La Niña, or neutral conditions occur. False alarms for a given category are evaluated in the other target subsets, so each curve alone does not provide a complete assessment of forecasting that category.

### 2.3 Lagged-atmosphere ensemble forecasts

We also examine explicit SamudrACE forecasts initialized with lagged atmospheric states. All 15 ensemble members share the same ocean initial condition, while their atmospheric states are taken from successive 6-hourly times preceding the nominal initialization, spanning 3.5 days. The perturbations sample sensitivity to small atmospheric initial conditions over this short interval, but do not sample uncertainty in the ocean state or broader coupled initial conditions.

These experiments are restricted to DJF El Niño targets and two initialization times: June of the event year and November of the preceding year.

We use this lagged-atmosphere framework in two settings:

i) **SamudrACE→CM4:** The initial ocean conditions and verification targets are taken from CM4, while SamudrACE generates the forecast ensemble using perturbed atmospheric initial conditions.

ii) **Perfect-SamudrACE**: Both the initial conditions and verification targets are taken from SamudrACE.

We use these forecasts to test whether the contrast between self-prediction and prediction of CM4 appears in explicit rollouts.

## 3 Results

### 3.1 Common-target evaluation against CERA-20C

We begin with CERA-20C, which provides a common target for the two analog libraries. Figure 1a shows DJF-mean ACC as a function of lead time. SamudrACE- and CM4-based forecasts have similar point estimates through approximately 7 months. SamudrACE ACC is lower at 8–12 months, broadly comparable again at 13–27 months, and lower beyond about 28 months. The emulator therefore shows no clear forecast advantage against this target.

Figure 1b shows 12-month-lead ACC in overlapping 30-year windows together with DJF Niño-3.4 variance. Both skill estimates vary through time. CM4-based ACC is substantially higher for windows centered between about 1950 and 1990. Across the overlapping 30-year windows, ACC is significantly and positively correlated with DJF Niño-3.4 variance for both forecast systems (Figure S1). The correlations remain positive when calculated from the three complete non-overlapping periods. Interpretation of the early CERA-20C period should be made with caution because subsurface ocean variability is less well constrained before the satellite era.

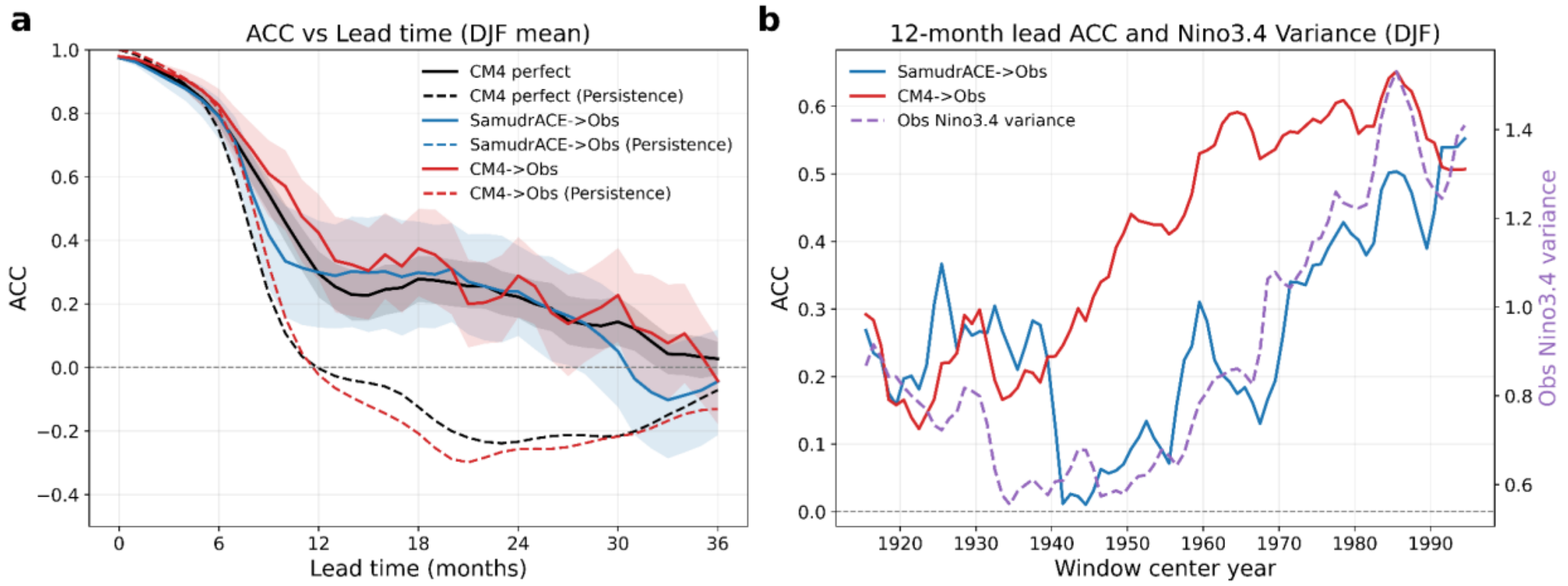

**Figure 1. ENSO analog hindcasts with CERA-20C as the common target.** (a) DJF-mean anomaly correlation coefficient (ACC) as a function of lead time for analog libraries drawn from CM4 and SamudrACE, together with persistence and the perfect-model CM4 reference. Because both hindcasts verify against CERA-20C, they share the same persistence forecast. Shading denotes pointwise 95% confidence intervals obtained from 1,000 replicates of a circular three-year moving-block bootstrap over initialization years. (b) Twelve-month-lead ACC calculated in overlapping 30-year windows, together with DJF Niño-3.4 variance in CERA-20C.

## 3.2 Common-target and perfect-model predictability

We next use CM4 as a common target before comparing the perfect-model experiments. In SamudrACE→CM4, CM4 supplies the target initial states and verifying Niño-3.4 evolution, while the analog trajectories are drawn from SamudrACE. RPSS is evaluated relative to the climatological distribution of the target system, allowing a direct comparison with perfect-model CM4 (Figures 2b and S2).

SamudrACE→CM4 RPSS is similar in magnitude to perfect-CM4 at short leads but falls below climatology beyond about nine months (Figures 3b and S3). The perfect-model experiments instead measure predictability within each system's own dynamics. SamudrACE reproduces the familiar seasonal structure of ENSO skill, with lower predictability for targets reached through boreal spring and higher predictability in boreal winter (Figure 2). However, the spring predictability barrier is weaker in SamudrACE than in CM4. In both systems, target-stratified RPSS is generally higher for El Niño and La Niña than for neutral conditions (Figure 3).

Perfect-SamudrACE RPSS is higher than perfect-CM4 over many target months, leads, and ENSO categories (Figures 2 and 3). Pointwise block-bootstrap analysis indicates significantly higher perfect-model RPSS in SamudrACE than in CM4 across most target months and lead times (Figure 2c). The uncertainty ranges in Figure 2d support the same overall contrast across most leads. Because the two perfect-model experiments are verified against their respective model trajectories, this comparison reflects a difference in self-predictability rather than forecast performance against a common target. The perfect-model contrast is insensitive to analog ensemble size over the tested range: perfect-SamudrACE RPSS exceeds perfect-CM4 RPSS for 10, 20, and 40 members (Figure S4).

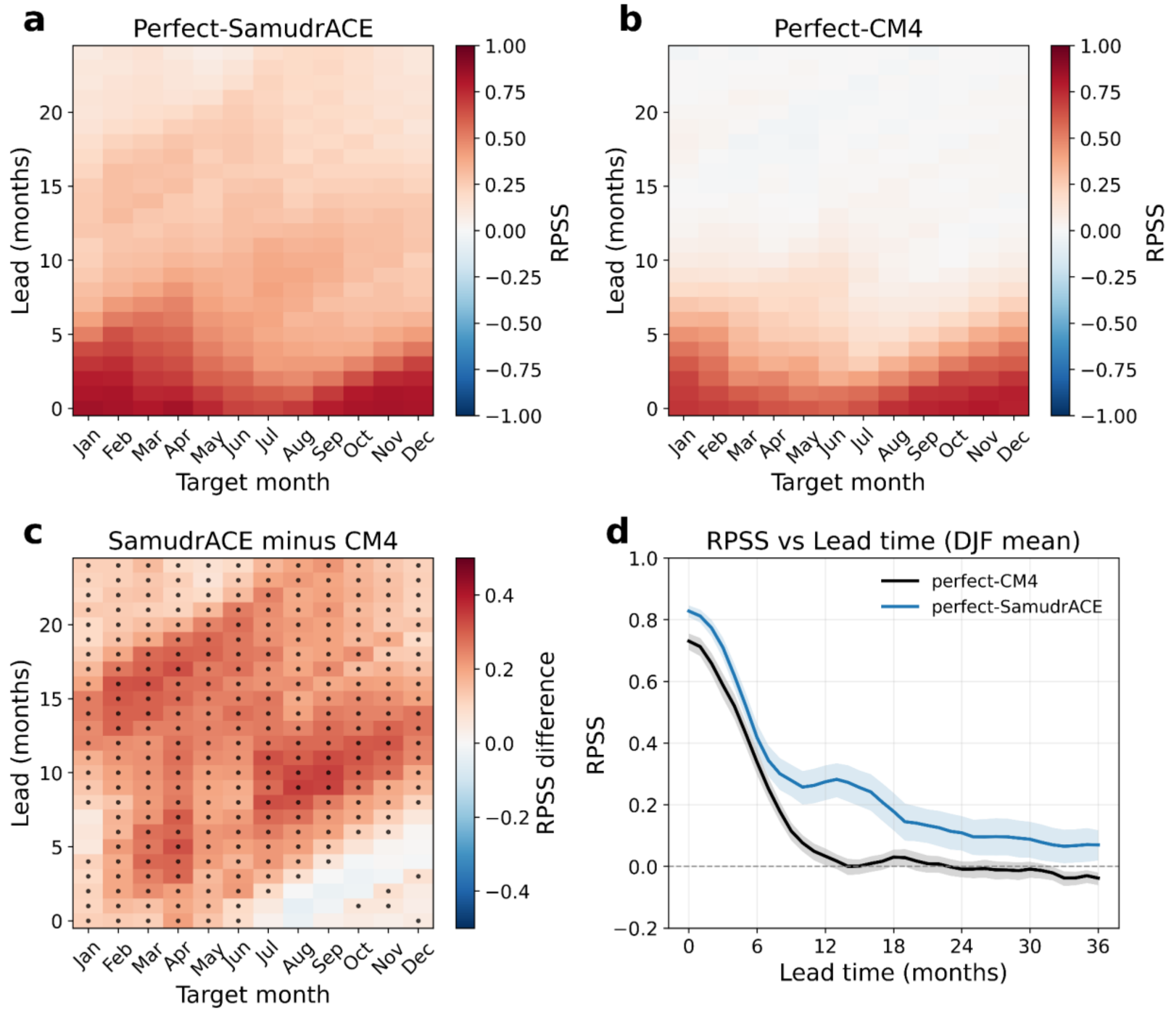

**Figure 2. Perfect-model ENSO predictability in SamudrACE and CM4.** (a) Ranked Probability Skill Score (RPSS) as a function of lead time and target month for perfect-model SamudrACE. (b) As in (a), but for perfect-model CM4. (c) SamudrACE minus CM4 RPSS. Stippling marks cells where the SamudrACE-minus-CM4 RPSS difference is statistically distinguishable from zero at the pointwise 95% confidence level. (d) DJF-mean RPSS as a function of lead time; shading denotes pointwise 95% confidence intervals from the three-year moving-block bootstrap. Positive RPSS denotes improvement over climatology within each target system.

### 3.3 Explicit lagged-atmosphere ensembles

The lagged-atmosphere ensembles replace analog selection with explicit coupled rollouts but sample only DJF El Niño cases at two leads and perturb only the atmosphere. We use them to test whether the distinction between self-prediction and prediction of CM4 also appears outside the analog framework.

Perfect-SamudrACE ensembles retain high RPSS at both sampled leads, whereas SamudrACE→CM4 estimates are lower and more uncertain (Figure 3). At the 13-month lead, the SamudrACE→CM4 95% interval spans −0.14 to 0.43 and includes zero, while the perfect-SamudrACE interval spans 0.57 to 0.87. The analog-forecast uncertainty intervals show the same qualitative contrast, with higher perfect-SamudrACE skill than SamudrACE→CM4 across most leads (Figure 3). The explicit rollouts therefore reproduce the qualitative contrast seen in the analog forecasts.

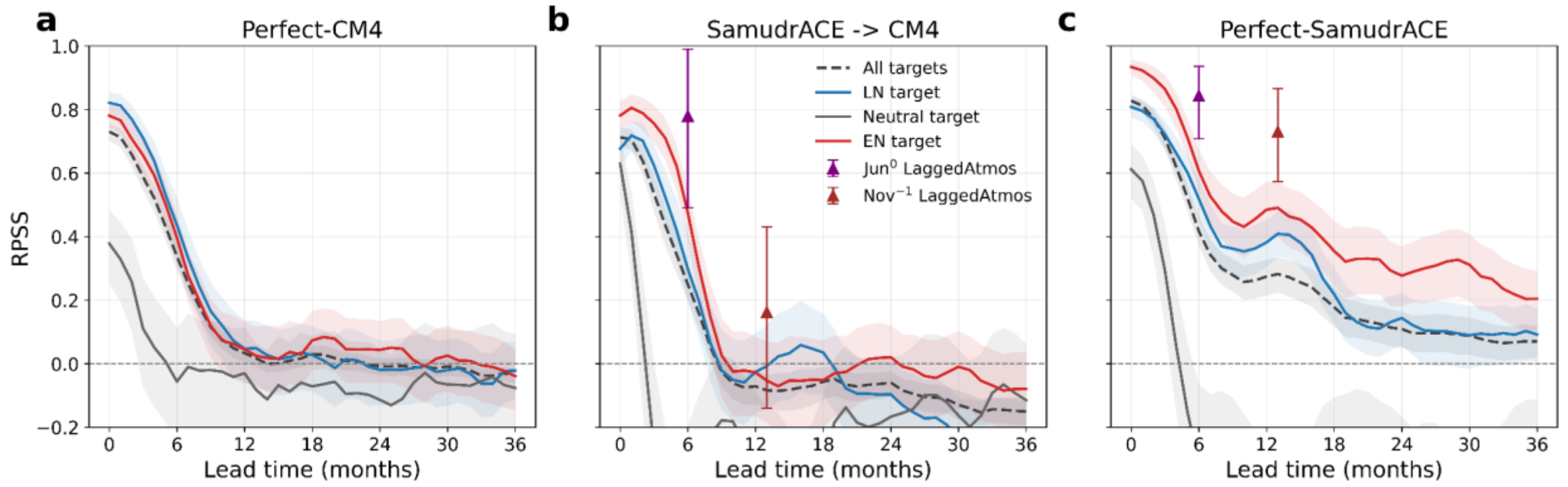

**Figure 3. Target-stratified DJF ENSO predictability and lagged-atmosphere ensembles.** RPSS is shown for (a) perfect-model CM4, (b) SamudrACE→CM4, and (c) perfect-model SamudrACE. Analog forecasts are stratified by target category: all targets, La Niña (LN), neutral, and El Niño (EN). Shading denotes pointwise 95% confidence intervals obtained from a three-year moving-block bootstrap over initialization years. Triangles show lagged-atmosphere ensembles for DJF El Niño targets initialized in June of the event year (Jun0) and November of the preceding year (Nov−1). Error bars show 95% confidence intervals obtained by bootstrapping target events.

### 3.4 Variability associated with the perfect-model contrast

To investigate why perfect-model skill is higher in SamudrACE than in CM4, we examine Niño-3.4 spectra, transitions following strong El Niño states, and sensitivity to preprocessing choices. These diagnostics characterize differences in variability that may help explain the perfect-model skill contrast.

SamudrACE exhibits substantially lower broad-band high-frequency Niño-3.4 variance than CM4, although individual spectral estimates can cross at the shortest periods (Figure 4a). Spectral smoothing does not alter the band-integrated result: high-frequency variance is approximately 59% lower in SamudrACE, yielding a larger ratio of ENSO-band to high-frequency variance (Figure 4b). Reduced short-timescale variability can make analog matching and self-verification easier, providing a plausible contribution to the perfect-model skill contrast. SamudrACE also has a narrower ENSO spectral peak near three years, compared with approximately six years in CM4, and variance at periods longer than five years is about 13% of the CM4 value. Niño-3.4 standard deviations are 0.66°C in SamudrACE and 0.83°C in CM4. The 30-year running standard deviation ranges from 0.47 to 0.82°C in SamudrACE and from 0.59 to 1.04°C in CM4 (Figure S5). ENSO amplitude modulation and forecast skill have been examined in coupled-model studies (Wittenberg et al., 2014; Ding et al., 2019).

The event-stratified diagnostics show a related difference in ENSO evolution. Both systems are more predictable after strong El Niño initial states, consistent with previously identified forecasts of opportunity (DiNezio et al., 2017; Lenssen et al., 2024; Wu et al., 2021). In SamudrACE, forecasts initialized from strong El Niño states show high skill first for La Niña targets and later for El Niño targets (Figure 4f). This more regular sequence can contribute to repeated maxima in self-predictability. The available diagnostics establish association only; testing causality would require a controlled perturbation of the emulator's short-timescale variability.

Preprocessing has a comparatively small effect. Regridding, masking, and monthly regularization increase annual-mean CM4 RPSS slightly at some short-to-intermediate leads (Figure S6), but the change is much smaller than the perfect-model SamudrACE–CM4 contrast. The tested preprocessing is necessary for the comparison but does not explain the major difference.

The ACC and persistence diagnostics provide a consistent view (Figure S2). In SamudrACE, the persistence correlation becomes strongly negative near 12 months and positive again near 36 months, whereas CM4 persistence approaches zero at longer leads. Negative RPSS at multiyear leads indicates performance below the climatological forecast rather than negative physical predictability. This persistence sign reversal, together with the local rebound in SamudrACE RPSS near 12 months (Figure 2d), is consistent with more regular oscillatory evolution in SamudrACE, although its causal origin is not established here.

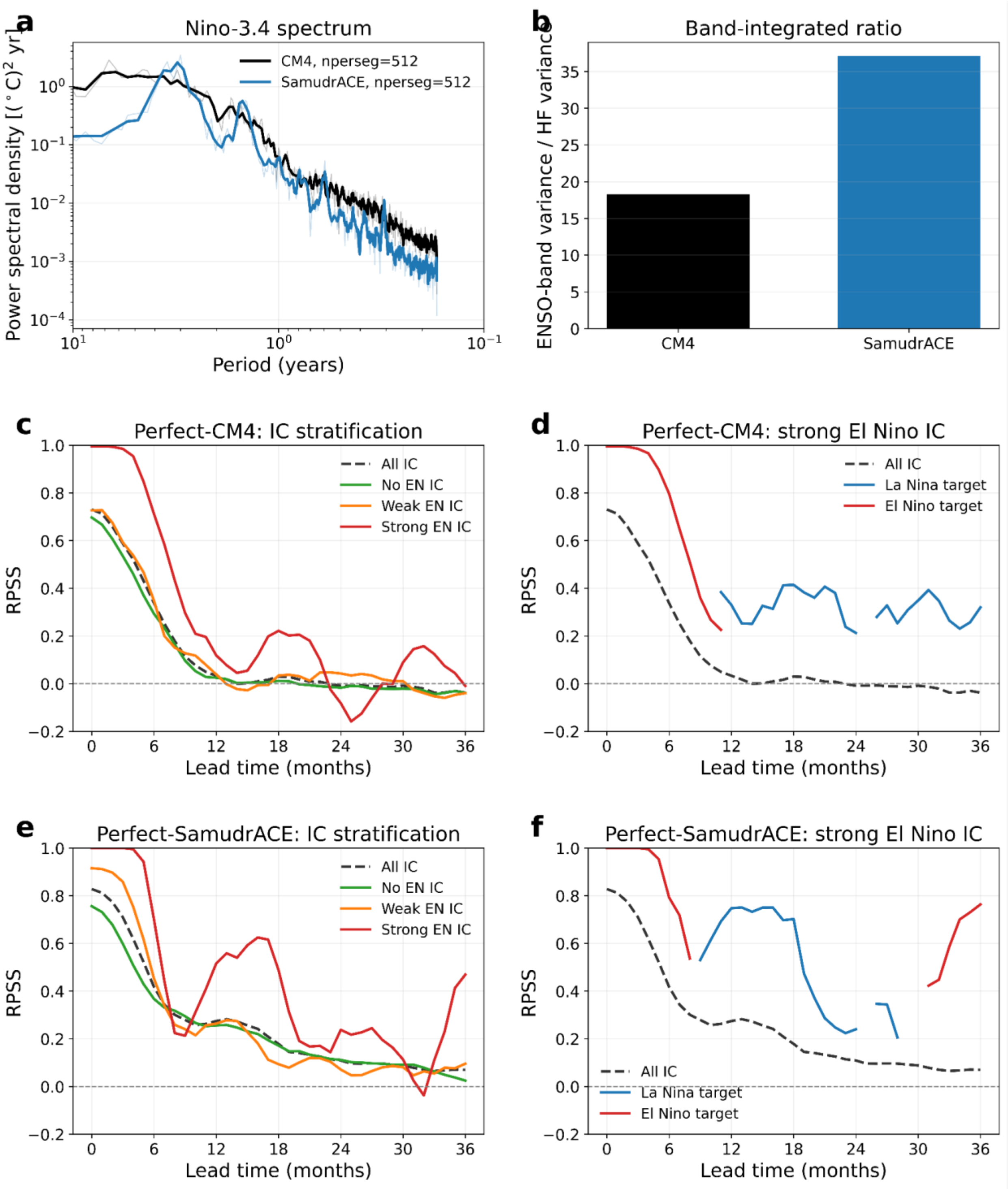

a
Nino-3.4 spectrum
Power spectral density [(°C)$^2$ yr]
$10^0$
$10^{-1}$
$10^{-2}$
$10^{-3}$
$10^{-4}$
CM4, nperseg=512
SamudrACE, nperseg=512
$10^1$ $10^0$ $10^{-1}$
Period (years)
b
Band-integrated ratio
ENSO-band variance / HF variance
0 5 10 15 20 25 30 35
CM4
SamudrACE
c
Perfect-CM4: IC stratification
RPSS
1.0 0.8 0.6 0.4 0.2 0.0 −0.2
All IC
No EN IC
Weak EN IC
Strong EN IC
0 6 12 18 24 30 36
Lead time (months)
d
Perfect-CM4: strong El Nino IC
RPSS
1.0 0.8 0.6 0.4 0.2 0.0 −0.2
All IC
La Nina target
El Nino target
0 6 12 18 24 30 36
Lead time (months)
e
Perfect-SamudrACE: IC stratification
RPSS
1.0 0.8 0.6 0.4 0.2 0.0 −0.2
All IC
No EN IC
Weak EN IC
Strong EN IC
0 6 12 18 24 30 36
Lead time (months)
f
Perfect-SamudrACE: strong El Nino IC
RPSS
1.0 0.8 0.6 0.4 0.2 0.0 −0.2
All IC
La Nina target
El Nino target
0 6 12 18 24 30 36
Lead time (months)

**Figure 4. Variability diagnostics associated with the perfect-model predictability contrast.** (a) Power spectra of the processed monthly Niño-3.4 index in CM4 and SamudrACE. Thick curves use 512-month segments to emphasize the broad-band comparison, whereas thin curves show the original 1024-month estimates. (b) Ratio of ENSO-band variance (2–7 years) to high-frequency variance (<0.5 year). (c,e) DJF RPSS after stratifying initial conditions into non-El Niño, weak El Niño, and strong El Niño states for CM4 and SamudrACE, respectively. (d,f) For forecasts initialized from strong El Niño states, RPSS further stratified by subsequent La Niña and El Niño target categories.

## 4 Discussion and Conclusions

SamudrACE shows the seasonal variation in ENSO forecast skill, but a weaker spring predictability barrier than CM4. Initial-state-stratified forecasts show higher skill after strong El Niño states in both systems. SamudrACE also shows higher perfect-model skill than CM4. However, this advantage does not carry over when SamudrACE- and CM4-based analog forecasts are evaluated against the same target: SamudrACE is more predictable from its own states but does not show a clear advantage in predicting a shared target.

The common-target experiments give the clearest comparison of forecast performance. Against CERA-20C, SamudrACE-based and CM4-based analog forecasts have similar ACC through roughly 7 months. SamudrACE ACC is lower at 8–12 months, broadly comparable again at 13–27 months, and lower beyond about 28 months. Against CM4, SamudrACE analog forecasts fall below climatology beyond about nine months. The higher RPSS in the perfect-SamudrACE experiments therefore indicates greater predictability within SamudrACE rather than superior performance on a shared target.

The internal contrast is associated with SamudrACE’s variability structure. High-frequency Niño-3.4 variance is reduced more strongly than ENSO-band variance, and ENSO evolution following strong El Niño initial states is more regular. These features may contribute to greater predictability from the emulator’s own states, but the diagnostics establish association rather than causality. Because this study examines a single coupled emulator, we do not infer that reduced high-frequency variance or more regular ENSO transitions are general properties of climate emulators. A similar reduction in variability has been noted in deterministic machine-learning weather forecasting systems (Bonavita, 2024), but whether the same mechanism applies across coupled climate emulators remains to be tested. Wu et al. (2026) find that stochastic emulation better maintains ENSO variability than a deterministic baseline in E3SMv3-trained SamudrACE, supporting the importance of evaluating variability alongside forecast skill.

SamudrACE is useful for predictability research because it enables stable, long coupled simulations at low computational cost, making large ensembles and long analog libraries substantially more accessible than with a conventional coupled climate model. For such applications, however, computational efficiency alone is not sufficient: the emulator must also reproduce the variability and dynamical evolution relevant to the forecast problem. Common-target experiments are therefore essential for determining whether high perfect-model skill reflects improved forecast performance or greater predictability within the emulator’s own dynamics.

## Acknowledgments

This project is supported by Schmidt Sciences, LLC.

## Conflict of Interest

The authors declare there are no conflicts of interest for this manuscript.

## Data Availability Statement

The CM4-trained SamudrACE preindustrial control simulation used in this study is available at https://huggingface.co/allenai/SamudrACE-CM4-piControl. The CERA-20C reanalysis (Laloyaux et al., 2018) was obtained from the European Centre for Medium-Range Weather Forecasts (ECMWF). The GFDL CM4 preindustrial control simulation is available from the Earth System Grid Federation (Guo et al., 2018).

Supporting Information for

# High ENSO Self-Predictability in CM4-Trained SamudrACE Does Not Translate into Better Forecast Skill

Jia-Rui Shi[1], Laure Zanna[1], and Alistair Adcroft[2]

[1]*Courant Institute School of Mathematics, Computing, and Data Science, New York University, New York, NY, USA*

[2]*Department of Chemical and Biomolecular Engineering, NYU Tandon School of Engineering, New York University, New York, NY, USA*

**Corresponding author*: Jia-Rui Shi

Email: jrshi.climate@gmail.com

**Contents of this file:**

Figures S1 to S6

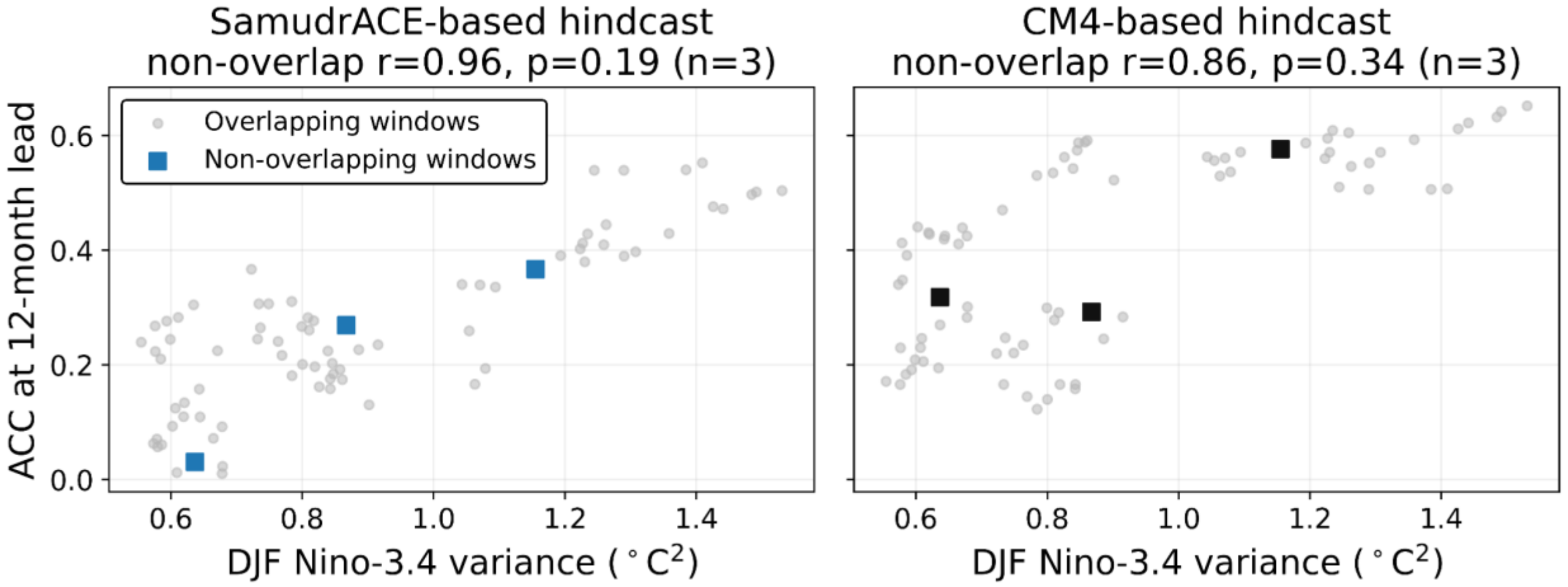

**Figure S1.** The relationship between DJF 12-month lead ACC and DJF Niño-3.4 variance across moving 30-year windows for SamudrACE-based and CM4-based observational hindcasts. Gray circles show all 80 overlapping windows, advanced in one-year increments; the corresponding Pearson correlation coefficients are $r=0.83$ and $r=0.71$ ($p<0.001$ for both), respectively. Colored squares show the three complete non-overlapping periods (1901–1930, 1931–1960, and 1961–1990); the corresponding correlations are $r=0.96$ ($p=0.19$) and $r=0.86$ ($p=0.34$), respectively.

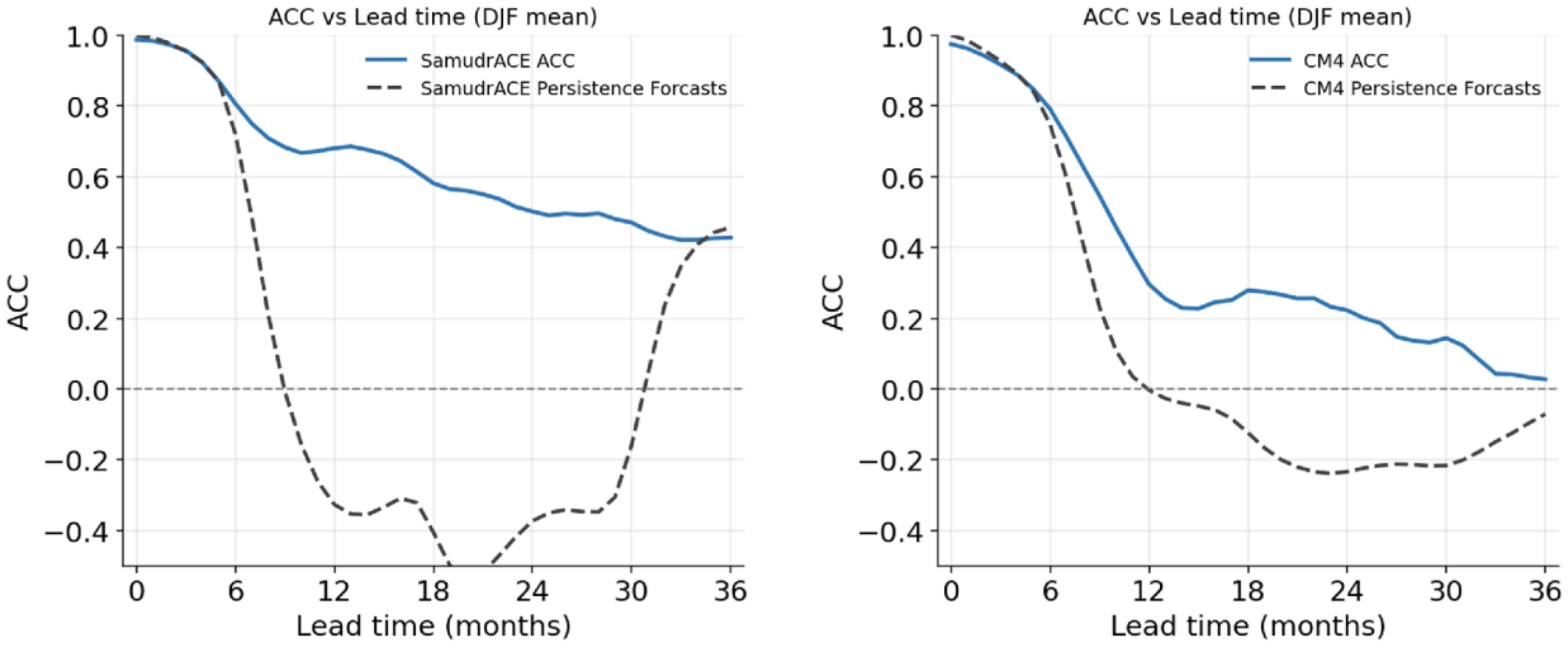

**Figure S2.** DJF-mean ACC is shown as a function of lead time for perfect-model SamudrACE and perfect-model CM4 analog forecasts, together with the corresponding persistence forecasts (dashed curve).

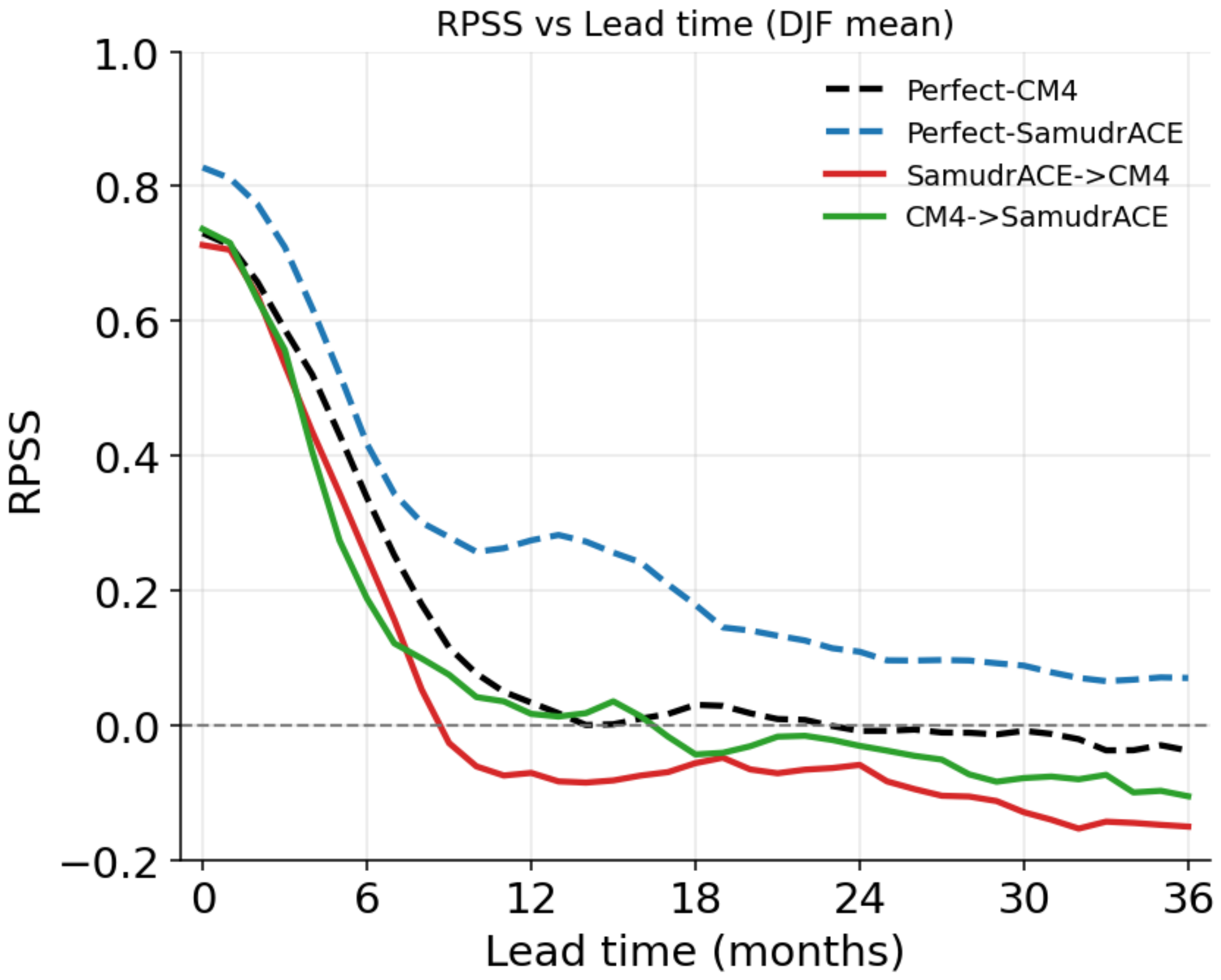

**Figure S3.** DJF-mean RPSS for perfect-model and cross-model analog experiments. Curves compare perfect-model CM4, perfect-model SamudrACE, SamudrACE→CM4, and CM4→SamudrACE configurations. Positive values indicate skill relative to climatology.

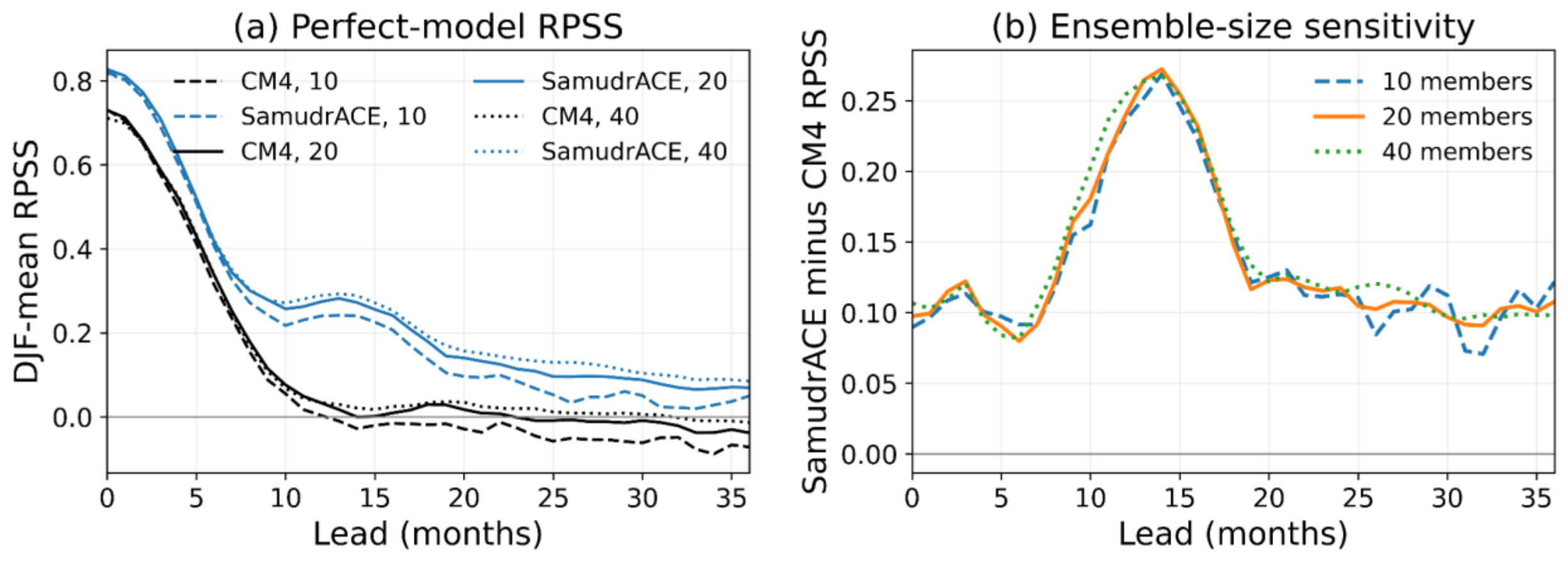

**Figure S4.** Sensitivity of perfect-model DJF-mean RPSS to analog ensemble size. (a) Perfect-model CM4 and SamudrACE RPSS using the first 10, 20, or 40 members from the archived set of 50 ranked analog candidates. (b) Perfect-SamudrACE minus perfect-CM4 RPSS for each ensemble size.

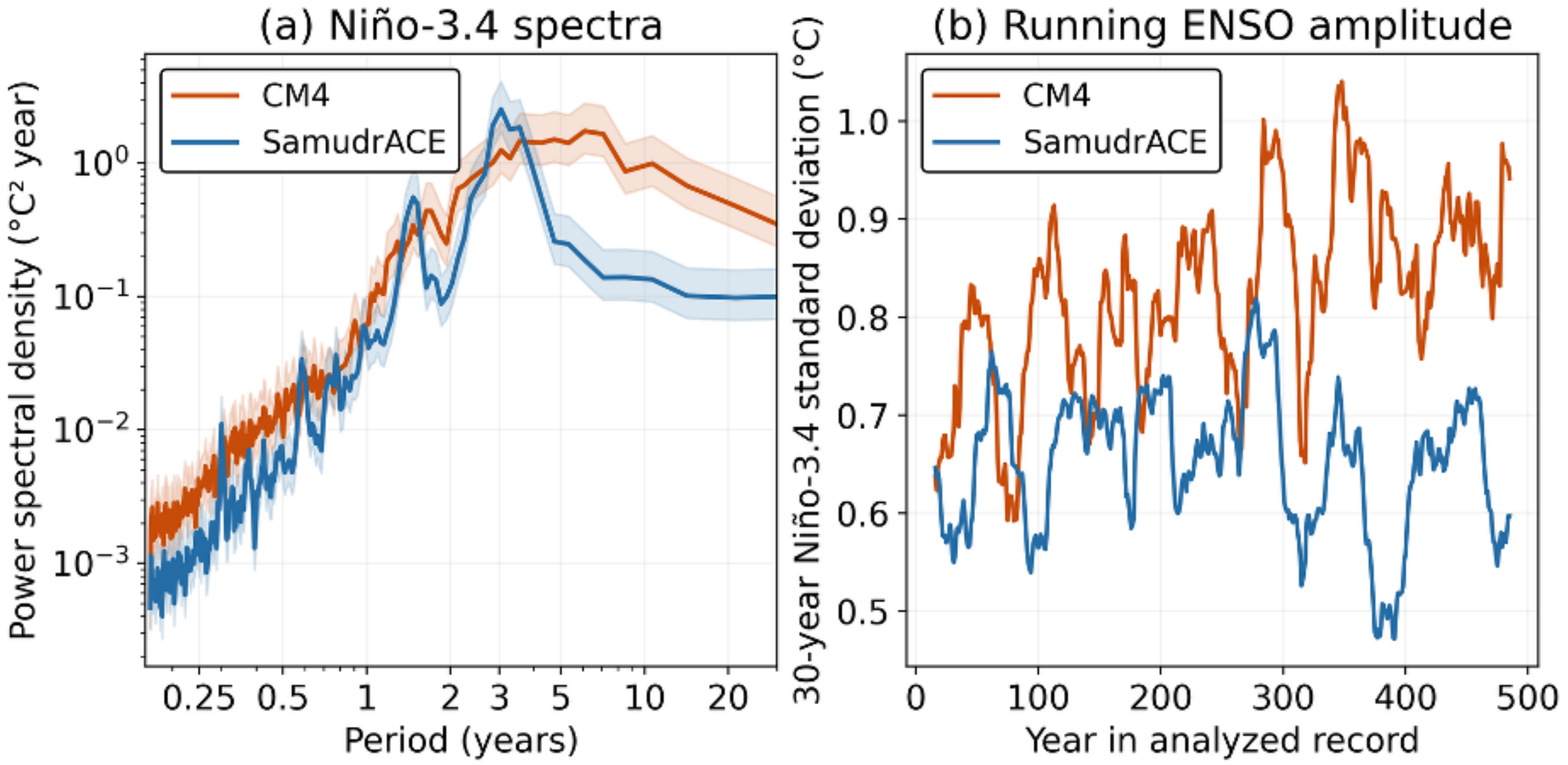

**Figure S5.** Niño-3.4 spectra and 30-year running amplitude in CM4 and SamudrACE. (a) Welch spectra calculated using 512-month Hann segments with 50% overlap. Shading shows approximate pointwise 95% confidence intervals under the assumption of stationarity. (b) Niño-3.4 standard deviation in 30-year windows from CM4 and SamudrACE.

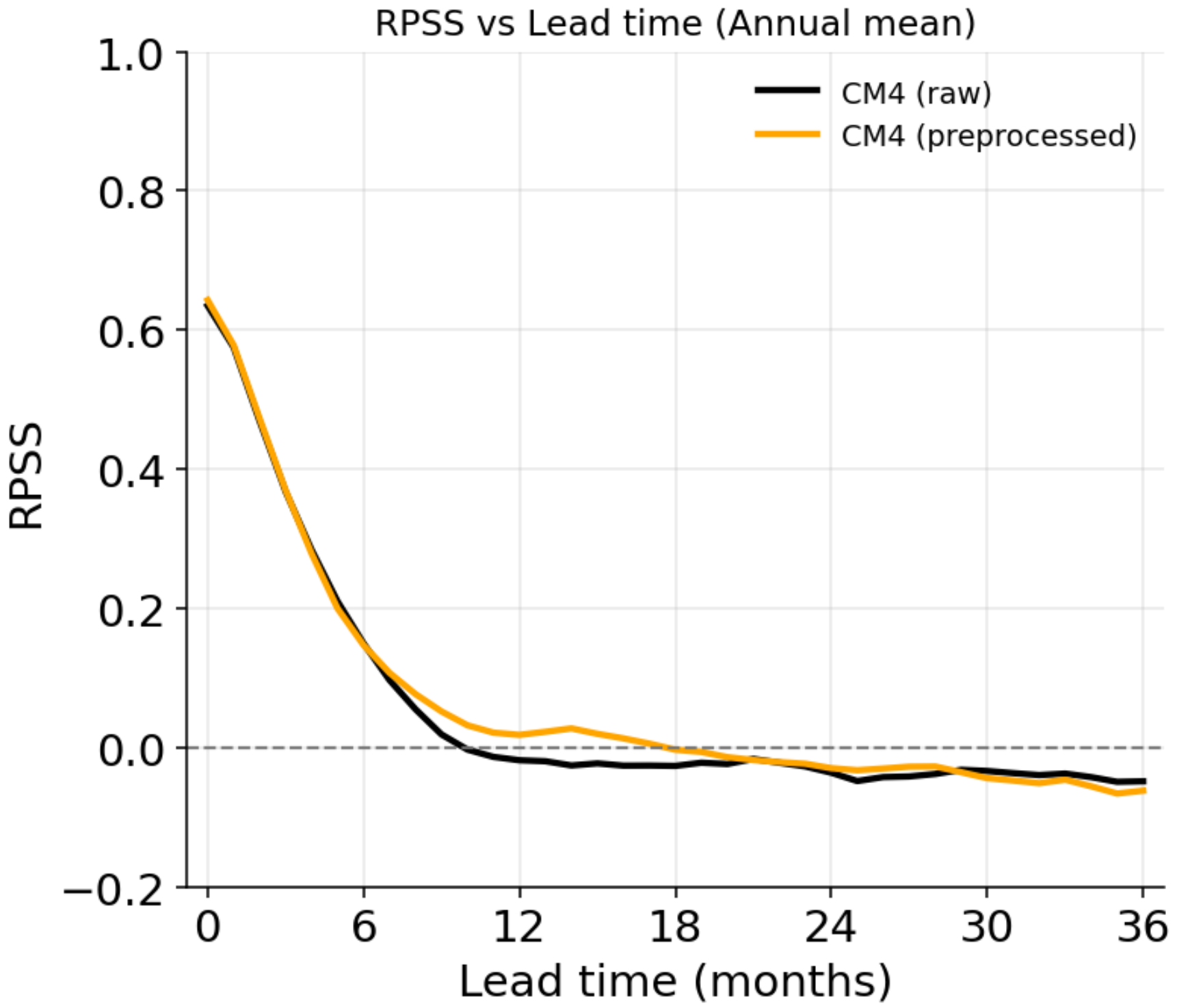

**Figure S6.** Sensitivity of CM4 analog forecast skill to preprocessing. Curves compare annual-mean RPSS computed from raw monthly CM4 data and from preprocessed CM4 data.